\IfFileExists{revtex4-2.cls}{%
  \documentclass[aps,pra,reprint,amsmath,amssymb]{revtex4-2}%
}{%
  \documentclass[aps,pra,reprint,amsmath,amssymb]{revtex4-1}%
}
\usepackage{graphicx}
\usepackage{times}
\usepackage{xcolor}
\newcommand{\ket}[1]{\lvert #1\rangle}
\newcommand{\bra}[1]{\langle #1\rvert}
\newcommand{\tr}{\operatorname{Tr}}
\newcommand{\loc}{\mathrm{loc}}
\newcommand{\out}{\mathrm{out}}
\newcommand{\HH}{\mathrm{H}}
\newcommand{\ee}{\mathrm{e}}
\newcommand{\oo}{\mathrm{o}}
\newcommand{\id}{\mathbb{I}}
\begin{document}
\lefthyphenmin=3
\righthyphenmin=3

\title{Hawking-induced enhancement of quantum battery capacity near an Einstein--Bumblebee black hole}
\author{Xiao-Li Huang}
\author{Si-Yu Liu}
\author{Xin-Ze Song}
\author{Xiang-Yue Yu}
\author{Shu-Min Wu}
\email{smwu@lnnu.edu.cn}
\affiliation{Department of Physics, Liaoning Normal University, Dalian 116029, China}

\begin{abstract}
Hawking radiation from an Einstein--Bumblebee black hole can enhance the capacity of a two-qubit quantum battery while degrading the entanglement between the qubits in Lorentz-violating spacetime. We derive an analytical expression for the battery capacity of two effective qubits subject to independent Dirac-field channels. The capacity quantifies the range of mean energies accessible through global unitary operations and, for an Ising interaction, is determined by the sum of the two largest eigenvalues of the reduced density matrix. For an even-parity Bell state, an eigenvalue crossing gives rise to a minimum in capacity when the two Hawking mixing probabilities coincide. For a single-excitation Bell state mixed with white noise, the capacity increases monotonically with either mixing probability, even after the concurrence vanishes. At fixed radial positions and local mode frequencies, increasing the Lorentz-violation parameter weakens Hawking mixing and suppresses the capacity enhancement for these mixed states. This counterintuitive enhancement of quantum battery capacity could serve as an indirect experimental signature of the Hawking effect.
\end{abstract}
\maketitle

\section{Introduction}

How much does entanglement tell us about the capacity of a quantum battery exposed to noise? Consider two Bell states of a two-qubit battery. Both are maximally entangled and have the same initial capacity, but their excitation patterns differ. A measurement in the occupation basis always finds one excitation in the first state and either zero or two in the second. A local process that preferentially populates empty modes can therefore affect the battery's capacity differently in the two states. For a mixed input, can the same process increase capacity even as it reduces entanglement? To address this question, we distinguish two measures of energy storage. Unitary control can lower the energy of a battery to that of its passive state~\cite{Alicki2013}. The maximum extractable work, or ergotropy, is the difference between the initial energy and this minimum~\cite{Allahverdyan2004}. The battery capacity introduced by Yang \textit{et al.}~\cite{Yang2023} is the full energy range on the state's unitary orbit. It depends only on the spectra of the state and the Hamiltonian. All pure states of a fixed battery have the same capacity, although their ergotropies and entanglement can differ. For an ensemble of identical systems in individually passive states, global control can extract all available work without generating entanglement~\cite{Hovhannisyan2013}. Pure states already attain the maximum capacity for a given Hamiltonian. A mixed state whose capacity lies below this bound can gain capacity if its eigenvalue distribution changes.

Relativistic quantum information combines quantum information theory, quantum field theory, and general relativity to investigate how noninertial motion and spacetime curvature influence the quantum resources and  information tasks accessible to observers \cite{SDF1,SDF2,SDF3,SDF4,SDF5,SDF6,SDF7,SDF8,SDF9,SDF10,
SDF11,SDF12,SDF13,SDF14,SDF15,SDF16,SDF17,SDF18,SDF19,
SDF20,SDF21,SDF22,SDF23,SDF24,SDF25,SDF26,SDF27}. Black holes provide a natural setting for exploring these effects through the thermal radiation associated with the event horizon~\cite{Hawking1975,Hartle1976}. In the Hartle--Hawking equilibrium state, the local temperature measured by a static observer increases as the observer approaches the horizon~\cite{Wald2001}. Near a Schwarzschild black hole, the loss of access to field modes beyond the horizon can degrade the entanglement shared by two observers~\cite{Martin2010}. For a Dirac field, tracing over the inaccessible modes also redistributes the populations of the accessible occupation states. Within the single-mode approximation, an initially empty mode acquires a finite occupation probability, whereas an initially occupied mode remains occupied. This asymmetry can enhance the population imbalance of a mixed state even as its quantum coherences decay. These competing effects reshape the spectrum of the accessible state, raising the possibility that Hawking radiation can increase battery capacity while reducing entanglement.

In a driven Unruh--DeWitt battery, the ergotropy depends on the detector's acceleration and transverse motion~\cite{Hao2023}. In the Ba\~nados--Teitelboim--Zanelli spacetime, Tian \textit{et al.}~\cite{Tian2025} found that a driven two-level battery can attain a higher peak mean energy than its isolated counterpart when the level spacing exceeds the drive amplitude and the local Hawking temperature is sufficiently high. A gain in energy, however, need not imply a gain in capacity. For a fixed Hamiltonian, a unitary pulse can take a battery from the minimum to the maximum mean energy on its unitary orbit without changing the width of this interval. Can tracing out the inaccessible modes widen the interval itself?

For a two-qubit Ising battery, each energy level is doubly degenerate. The capacity therefore increases precisely when the sum of the two largest eigenvalues of the exterior state increases. To study how this sum changes, we vary the mixing probability of one mode while keeping that of the other fixed. Consider two static observers, Alice and Bob, who measure the same local frequency. With  dimensionless radius  $R_A$ fixed, Bob's mode experiences weaker mixing than Alice's for $R_B>R_A$ and stronger mixing for $R_B<R_A$. This comparison allows us to test whether a change in eigenvalue ordering can reverse the trend in capacity as the two mixing probabilities cross.

In the static black-hole solution of Einstein--Bumblebee gravity~\cite{Casana2018}, spontaneous Lorentz symmetry breaking allows the surface gravity to vary while the mass parameter $M$ and the horizon area remain fixed. For a Bell pair with only one mode subject to Hawking mixing, Liu \textit{et al.}~\cite{Liu2025} found that increasing the Lorentz-violation parameter can reduce the loss of logarithmic negativity. Here, both modes undergo mixing. We ask whether the same change in geometry can preserve concurrence at the cost of a smaller capacity gain. We also ask whether measurements at fixed radii can distinguish a change in the geometry from a change in the local frequency. For the even-parity Bell state, we find that the two middle eigenvalues exchange order at equal mixing probabilities, producing a minimum in capacity. The single-excitation Bell state retains its full capacity. For a mixture of this state and white noise, we prove that the capacity increases strictly with either mixing probability for every Bell weight $0<p<1$, even when the concurrence is zero. At fixed radii, the Lorentz-violation parameter acts through a common rescaling of the local frequency in both channels.

The remainder of this paper is organized as follows. In Sec.~II, we introduce the Einstein--Bumblebee black hole spacetime and describe the transformation of Dirac field modes for static observers near the event horizon. In Sec.~III, we derive the reduced density matrix of the accessible two-qubit system and obtain analytical expressions for the quantum battery capacity and concurrence. In Sec.~IV, we investigate how the initial state, the observers' radial positions, the mode frequency, and the Lorentz-violation parameter affect the battery capacity and concurrence, with particular emphasis on the physical mechanism underlying Hawking-induced capacity enhancement. Finally, we summarize our main findings in Sec.~V.

\section{Static observers and Dirac modes}
\label{sec:geometry}
\subsection{Geometry and local temperature}

We set $G=c=\hbar=k_{\rm B}=1$. The static, spherically symmetric solution  has the line element \cite{Casana2018}
\begin{equation}\label{metric}
 ds^2=-F(r)dt^2+\frac{1+\ell}{F(r)}dr^2+r^2d\Omega^2 ,
\end{equation}
where $F(r)=1-2M/r$, $M>0$, and $d\Omega^2$ is the metric on the unit sphere. The dimensionless parameter $\ell>-1$ measures the departure from the Schwarzschild geometry. We normalize $t$ so that $g_{tt}\to-1$ as $r$ tends to infinity. For $\ell\ne0$, the radial metric coefficient tends to $1+\ell$, so this normalization does not imply that the spatial metric approaches that of Minkowski spacetime.

Let $r_h=2M$ and $F'_h=F'(r_h)$. For $0<r-r_h\ll r_h$, the radial part of Eq.~(\ref{metric}) becomes
\begin{equation}\label{near}
 ds^2_{(2)}\simeq -F'_h(r-r_h)dt^2+
 \frac{1+\ell}{F'_h(r-r_h)}dr^2 .
\end{equation}
The proper radial distance from the horizon along a constant-$t$ slice is
\begin{equation}\label{distance}
 \zeta=\int_{r_h}^r\sqrt{\frac{1+\ell}{F(r')}}\,dr'
 \simeq 2\sqrt{\frac{(1+\ell)(r-r_h)}{F'_h}} .
\end{equation}
A static observer at $r_0$ measures proper time $d\tau=\sqrt{F_0}\,dt$, where $F_0=F(r_0)$. Substitution gives the Rindler form
\begin{equation}\label{rindler}
 ds^2_{(2)}\simeq -\frac{\kappa^2\zeta^2}{F_0}d\tau^2+d\zeta^2,
 \quad \kappa=\frac{F'_h}{2\sqrt{1+\ell}} .
\end{equation}
Here $\kappa$ is the surface gravity associated with the Killing field $\partial_t$.

For a static observer, the time component of the four-velocity is $u^t=1/\sqrt{F(r)}$. The four-acceleration is purely radial, with $a^r=F'(r)/[2(1+\ell)]$. Its magnitude is
\begin{equation}\label{acc}
 a(r)=\sqrt{a^\mu a_\mu}=\frac{F'(r)}{2\sqrt{(1+\ell)F(r)}} .
\end{equation}
Taking the horizon limit of the redshifted acceleration gives
\begin{equation}\label{gravity}
 \kappa=\lim_{r\to r_h^+}\sqrt{F(r)}\,a(r)
 =\frac{1}{4M\sqrt{1+\ell}} .
\end{equation}
Equivalently, $F'_h=2\sqrt{1+\ell}\,\kappa$. The Hawking temperature is $T_{\HH}=\kappa/(2\pi)$~\cite{Hawking1975}. The Tolman temperature of the equilibrium state~\cite{Wald2001} and the proper acceleration at $R_0=r_0/r_h$ obey
\begin{equation}\label{tolman}
 T_{\loc}(r_0)=\frac{T_{\HH}}{\sqrt{F_0}},\qquad
 a(r_0)=\frac{\kappa}{R_0^2\sqrt{F_0}} .
\end{equation}
Thus $a(r_0)/(2\pi)$ agrees with $T_{\loc}(r_0)$ only to leading order near the horizon. We use the local temperature in the mode transformation below.

\subsection{Horizon-regular modes}

In the exterior region, we introduce the tortoise coordinate
\[
 r_*=\sqrt{1+\ell}\left[r+2M\ln\left(\frac{r}{2M}-1\right)\right]
\]
and set $u=t-r_*$ and $v=t+r_*$. The radial metric reads
\begin{equation}\label{null}
 ds^2_{(2)}=-F(r)\,du\,dv .
\end{equation}
With the Kruskal coordinates
\begin{equation}\label{kruskal}
 U=-\kappa^{-1}e^{-\kappa u},\qquad
 V=\kappa^{-1}e^{\kappa v},
\end{equation}
we obtain
\begin{equation}\label{regular}
 \begin{aligned}
 ds^2_{(2)}&=-F(r)e^{-2\kappa r_*}dU\,dV\\
 &=-\frac{2M}{r}e^{-r/(2M)}dU\,dV .
 \end{aligned}
\end{equation}
The metric coefficient tends to $-e^{-1}$ at the horizon. In these coordinates, the time translations that define positive frequency for static observers act as boosts. The corresponding generators are
\begin{equation}\label{boost}
 \partial_t=\kappa(V\partial_V-U\partial_U),\qquad
 \partial_\tau=F_0^{-1/2}\partial_t
\end{equation}
along the static worldline at $r_0$. Rescaling Killing time by the constant $\sqrt{F_0}$ leaves the static positive-frequency subspace unchanged.

\begin{figure*}[t]
\centering
\includegraphics[width=0.99\textwidth]{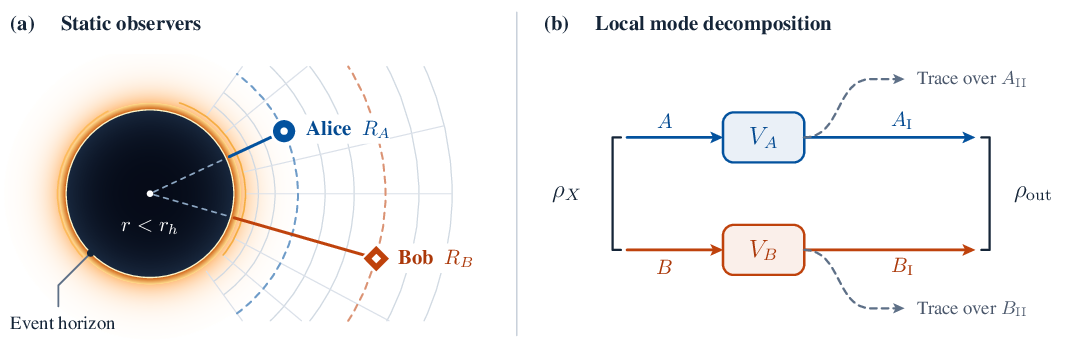}
\caption{\label{fig:setup}(a) Alice (circle) and Bob (diamond) are static observers at dimensionless radii $R_A$ and $R_B$ in the same exterior region. Radial separations are exaggerated for clarity. (b) The isometries $V_A$ and $V_B$ in Eqs.~(\ref{vac}) and (\ref{one}) map each input mode to an accessible mode (solid line) and its inaccessible partner (dashed line). Tracing out both partners gives the two-qubit state $\rho_{\out}$.}
\end{figure*}

We treat the Dirac field as a minimally coupled test field and neglect scattering by the exterior potential. For each of two orthogonal modes, we retain a single exterior particle mode (I) and its inaccessible antiparticle partner (II). For each pair, we use the Dirac mode transformation \cite{Liu2025}. The validity of this single-mode approximation depends on the choice of wave packet~\cite{Bruschi2010}. Ref.~\cite{Martin2010} goes beyond this approximation in its analysis of entanglement near a Schwarzschild horizon. We fix the spin labels and mode ordering and absorb an irrelevant phase into the partner basis. The vacuum and one-particle states in the selected sector are
\begin{equation}\label{vac}
 \ket{0}_{\HH}=\cos\alpha\,\ket{0}_{\rm I}\ket{0}_{\rm II}
       +\sin\alpha\,\ket{1}_{\rm I}\ket{1}_{\rm II},
\end{equation}
\begin{equation}\label{one}
 \ket{1}_{\HH}=\ket{1}_{\rm I}\ket{0}_{\rm II}.
\end{equation}
The Hartle--Hawking description assumes equilibrium and excludes a net evaporation flux~\cite{Wald2001}.

For each observer $j=A,B$, we write $R_j=r_j/(2M)$ and $F_j=1-1/R_j$. A mode with local frequency $\Omega_j$ has a Killing frequency of $\nu_j=\sqrt{F_j}\,\Omega_j$. We define the dimensionless local frequency $\omega_j=M\Omega_j$. The Fermi--Dirac occupation probability determines the mixing angle through
\begin{equation}\label{mix}
 \begin{aligned}
 \tan\alpha_j
 &=e^{-\Omega_j/[2T_{\loc}(r_j)]}=e^{-\pi\nu_j/\kappa}\\
 &=\exp\!\left[-4\pi\omega_j\sqrt{(1+\ell)(1-1/R_j)}\right].
 \end{aligned}
\end{equation}
In particular, $\sin^2\alpha_j=[1+\exp(2\pi\nu_j/\kappa)]^{-1}$. The radial scans compare static configurations at a fixed \emph{local} frequency. If the Killing frequency were held fixed, the mixing probability would be independent of radius. The endpoint $R_j=1$ denotes the limit from outside the horizon.

\section{Capacity and concurrence of the accessible state}
\label{sec:capacity}

\subsection{Local channels and the reduced density matrix}

Let $x=\sin^2\alpha_A$, $y=\sin^2\alpha_B$, and $Q=(1-x)(1-y)$. Tracing out mode II gives a channel $\mathcal{N}_u$ with Kraus operators
\[
K_0(u)=
\begin{pmatrix}
\sqrt{1-u} & 0\\
0 & 1
\end{pmatrix},
\quad
K_1(u)=
\begin{pmatrix}
0 & 0\\
\sqrt{u} & 0
\end{pmatrix}.
\]
Here $u$ denotes either $x$ or $y$, with $0\leq u\leq1/2$. The channel transfers population from $\ket{0}$ to $\ket{1}$ and leaves $\ket{1}$ unchanged. It is nonunital for $u>0$ and can therefore increase the population imbalance of a mixed state.

In the ordered basis $\{\ket{00},\ket{01},\ket{10},\ket{11}\}$, the input two-qubit $X$ state has the form
\begin{equation}\label{input}
 \rho_X=
 \begin{pmatrix}
 \rho_{11}&0&0&\rho_{14}\\
 0&\rho_{22}&\rho_{23}&0\\
 0&\rho_{23}^*&\rho_{33}&0\\
 \rho_{14}^*&0&0&\rho_{44}
 \end{pmatrix}.
\end{equation}
The populations satisfy $\rho_{ii}\geq0$ and $\sum_i\rho_{ii}=1$. Positivity also requires $|\rho_{14}|^2\leq\rho_{11}\rho_{44}$ and $|\rho_{23}|^2\leq\rho_{22}\rho_{33}$. We allow complex coherences.

As shown in Fig.~\ref{fig:setup}, the two channels act independently. The accessible state retains the $X$ structure of the input and takes the form
\begin{equation}\label{output}
 \begin{aligned}
 \rho_{\out}&=(\mathcal{N}_x\otimes\mathcal{N}_y)(\rho_X)\\
 &=\begin{pmatrix}
 a&0&0&w\\
 0&b&z&0\\
 0&z^*&c&0\\
 w^*&0&0&d
 \end{pmatrix},
 \end{aligned}
\end{equation}
with entries
\begin{equation}\label{entries}
 \begin{aligned}
 a&=Q\rho_{11},\\
 b&=(1-x)(\rho_{22}+y\rho_{11}),\\
 c&=(1-y)(\rho_{33}+x\rho_{11}),\\
 d&=\rho_{44}+x\rho_{22}+y\rho_{33}+xy\rho_{11},\\
 w&=\sqrt{Q}\,\rho_{14},\qquad z=\sqrt{Q}\,\rho_{23}.
 \end{aligned}
\end{equation}
Although both coherences are attenuated by the same factor, the populations in the two parity sectors change differently.

\begin{figure*}[t]
\centering
\includegraphics[width=0.98\textwidth]{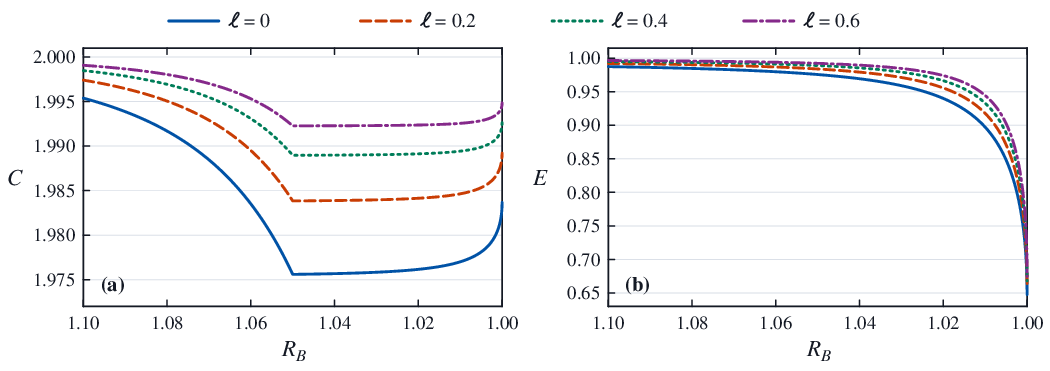}
\caption{\label{fig:bell}Capacity (a) and concurrence (b) for the input $\ket{\Phi^+}$ as Bob's dimensionless radius $R_B$ decreases from left to right. Alice remains at $R_A=1.05$, and both modes have the same dimensionless local frequency $\omega=0.8$. The capacity reaches its minimum at $R_B=R_A$ for every value of $\ell$. The right endpoint corresponds to the limit $R_B\to1^+$.}
\end{figure*}

\subsection{Energy range and entanglement}

For a fixed Hamiltonian $H$, we define the mean energy after a unitary operation as $\mathcal{E}(U)=\tr(HU\rho U^\dagger)$. The battery capacity is then given by~\cite{Yang2023}
\[
 C(\rho,H)=\max_U\mathcal{E}(U)-\min_U\mathcal{E}(U).
\]
Arrange the eigenvalues $\lambda_i$ of $\rho$ and $\epsilon_i$ of $H$ separately in nondecreasing order. Pairing the two sets of eigenvalues in the same order gives the maximum mean energy, while pairing them in opposite orders gives the minimum. Thus,
\begin{equation}\label{capacity}
 C(\rho,H)=\sum_{i=0}^{d-1}\epsilon_i(\lambda_i-\lambda_{d-1-i}),
\end{equation}
where $d$ denotes the dimension of the Hilbert space. In contrast, the ergotropy is $\mathcal{E}(\id)-\min_U\mathcal{E}(U)$~\cite{Allahverdyan2004}.

We take $H=\sigma_z\otimes\sigma_z$ and express energies in units of the positive Ising coupling. The energy levels are $-1,-1,1,1$. For the four eigenvalues $\lambda_0\leq\lambda_1\leq\lambda_2\leq\lambda_3$ of $\rho_{\out}$, Eq.~(\ref{capacity}) gives
\begin{equation}\label{ising}
 C=2(\lambda_3+\lambda_2-\lambda_1-\lambda_0).
\end{equation}
Since the eigenvalues sum to unity, $C=4(\lambda_3+\lambda_2)-2$ and $0\leq C\leq2$. Thus, the capacity increases precisely when the sum of the two largest eigenvalues increases. We quantify entanglement by the two-qubit concurrence~\cite{Wootters1998}. For the $X$ state in Eq.~(\ref{output}), the concurrence takes the form~\cite{Rafsanjani2012}
\begin{equation}\label{concurrence}
 E=2\max\left\{0,\,|w|-\sqrt{bc},\,|z|-\sqrt{ad}\right\}.
\end{equation}

We optimize over all global unitaries on the effective qubits. The Ising coupling is independent of the field frequency. Identifying bare fermionic modes with qubits requires care because of fermionic superselection rules~\cite{Friis2013}. For two isolated fermionic modes, $\sigma_z\otimes\sigma_z=(-1)^{n_A+n_B}$ is the total parity operator, where $n_j$ is the occupation number of mode $j$. Every parity-preserving two-mode unitary commutes with this operator. Restricting the optimization to those operations would give zero capacity for this Hamiltonian. The nonzero capacities below thus refer to an effective qubit realization of the channel.

\subsection{Which eigenvalues determine the capacity?}

The even and odd blocks of $\rho_{\out}$ have traces $t_{\ee}=a+d$ and $t_{\oo}=b+c$. Their eigenvalue splittings are
\begin{equation}\label{gaps}
 \begin{aligned}
 \Delta_{\ee}&=\sqrt{(a-d)^2+4|w|^2},\\
 \Delta_{\oo}&=\sqrt{(b-c)^2+4|z|^2}.
 \end{aligned}
\end{equation}
Each block has eigenvalues $(t_k\pm\Delta_k)/2$ for $k=\ee,\oo$. The two largest eigenvalues either belong to the same block or are the larger eigenvalues of their respective blocks. Their sum is therefore the maximum of $t_{\ee}$, $t_{\oo}$, and $(1+\Delta_{\ee}+\Delta_{\oo})/2$. Eq.~(\ref{ising}) then yields
\begin{equation}\label{block}
 C=2\max\left\{|t_{\ee}-t_{\oo}|,\,\Delta_{\ee}+\Delta_{\oo}\right\}.
\end{equation}
This expression makes the competing effects of the channel explicit. Attenuating the coherences tends to reduce the splittings, whereas unequal populations can increase them. The concurrence depends on whether the magnitude of either coherence exceeds its threshold in Eq.~(\ref{concurrence}).

\begin{figure*}[t]
\centering
\includegraphics[width=0.98\textwidth]{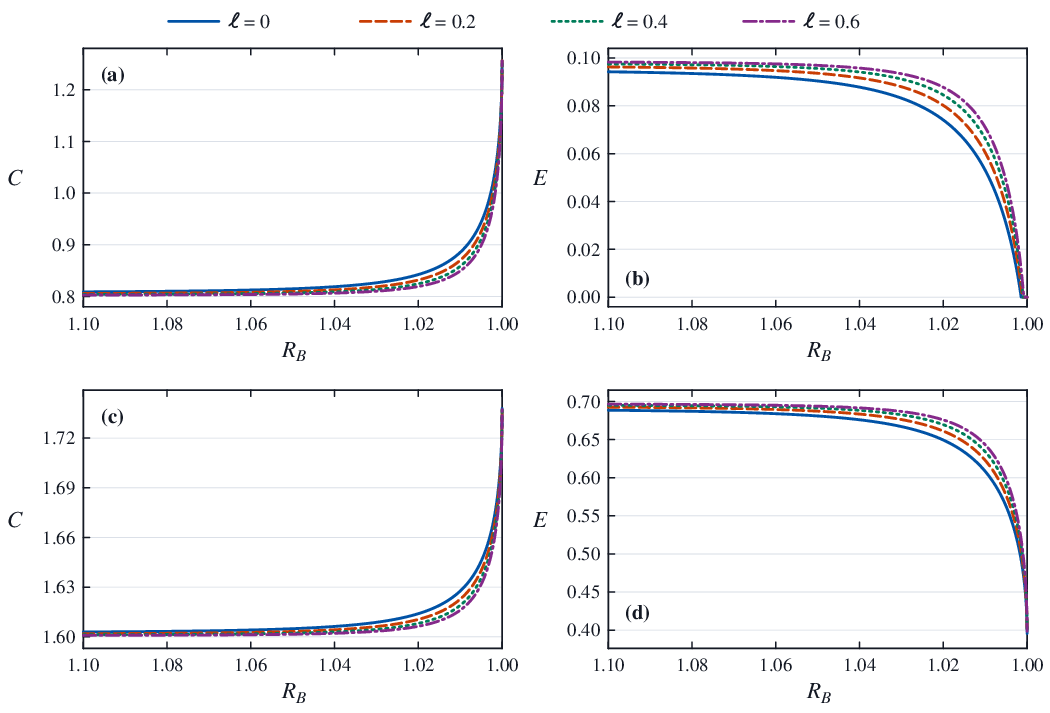}
\caption{\label{fig:mixed}Capacity (left) and concurrence (right) for the noisy Bell states of Eq.~(\ref{family}). The upper and lower rows correspond to $p=0.4$ and $p=0.8$, respectively. The radii, frequencies, and line styles are the same as in Fig.~\ref{fig:bell}. For both inputs, the capacity increases as Bob's radius decreases. In panel (b), the concurrence vanishes before the horizon limit is reached.}
\end{figure*}

\section{State dependence of the Hawking response}
\label{sec:results}
We set $\omega_A=\omega_B=\omega$. In the radial scans, we hold $R_A=1.05$ and $\omega=0.8$ fixed and decrease $R_B$ from $1.10$ toward unity. It follows from Eq.~(\ref{mix}) that $y$ increases while $x$ remains fixed. We use $\ell=0,0.2,0.4,0.6$ to illustrate the parameter dependence of the model. These values are not estimates of an astrophysical coupling.

\subsection{An eigenvalue crossing for the even-parity Bell state}

Consider the input $\ket{\Phi^+}=(\ket{00}+\ket{11})/\sqrt{2}$. The odd block is diagonal, with entries $b=(1-x)y/2$ and $c=x(1-y)/2$. The even block has a determinant of $bc$ and a trace of at least $b+c$. Its two eigenvalues therefore bracket $b$ and $c$. The larger of $b$ and $c$ is the second-largest eigenvalue of the full state. Using $s=x+y$ and $\delta=x-y$, we obtain
\begin{equation}\label{bell}
 \begin{aligned}
 C_{\Phi}&=\sqrt{s^2+4Q}+|\delta|,\\
 E_{\Phi}&=\sqrt Q\,(1-\sqrt{xy}).
 \end{aligned}
\end{equation}
The concurrence decreases with $y$. The capacity has a cusp at $y=x$ because $b$ and $c$ exchange order there. Indeed, for $y\ne x$,
\begin{equation}\label{bellprime}
 \frac{\partial C_{\Phi}}{\partial y}
 =\frac{y+3x-2}{\sqrt{s^2+4Q}}+\operatorname{sgn}(y-x).
\end{equation}
The square of the denominator exceeds $(y+3x-2)^2$ by $8x(1-x)$. For $0<x\leq1/2$, the derivative is negative for $y<x$ and positive for $y>x$ whenever the respective intervals are nonempty. At $x=0$, the capacity is constant.

For equal nonzero local frequencies, the minimum occurs exactly at $R_B=R_A$ [Fig.~\ref{fig:bell}(a)]. For example, at $\ell=0$, the capacity falls to $1.9756$ and then rises to $1.9837$ in the horizon limit. It remains below the input value of 2. In the same limit, the concurrence falls to $0.6477$ [Fig.~\ref{fig:bell}(b)]. Increasing $\ell$ raises both quantities over the radial range shown.

\subsection{Monotonic enhancement for noisy odd-parity Bell states}

The mixed states in Fig.~\ref{fig:mixed} belong to the family
\begin{equation}\label{family}
 \begin{aligned}
 \rho_p&=\frac{1-p}{4}\id_4+p\ket{\Psi^+}\bra{\Psi^+},\\
 \ket{\Psi^+}&=(\ket{01}+\ket{10})/\sqrt{2},\qquad 0\leq p\leq1 .
 \end{aligned}
\end{equation}
Here $p$ is the weight of the Bell component. The input capacity is $2p$, and the input concurrence is $\max\{0,(3p-1)/2\}$. In particular, $p=0.4$ and $0.8$ correspond to initial concurrences of $0.1$ and $0.7$, respectively.

For these states, $\Delta_{\ee}=s/2$ and $\Delta_{\oo}=\sqrt{\delta^2/4+p^2Q}$. Since $|t_{\ee}-t_{\oo}|=|xy-pQ|\leq s/2+p\sqrt{Q}$, the sum of the splittings always determines the capacity. Defining $D_p=(1-p)(1+xy)+(1+p)s$, we obtain from Eqs.~(\ref{concurrence}) and (\ref{block})
\begin{equation}\label{mixed}
 \begin{aligned}
 C_p&=s+\sqrt{\delta^2+4p^2Q},\\
 E_p&=\sqrt Q\max\left\{0,\,p-\tfrac12\sqrt{(1-p)D_p}\right\}.
 \end{aligned}
\end{equation}
The concurrence is nonincreasing in each mixing probability. In contrast,
\begin{equation}\label{mixedprime}
 \frac{\partial C_p}{\partial y}
 =1+\frac{y-x-2p^2(1-x)}{\sqrt{\delta^2+4p^2Q}} .
\end{equation}
In the fraction on the right-hand side, the square of the denominator exceeds that of the numerator by $4p^2(1-p^2)(1-x)^2>0$ for $0<p<1$. Thus, $C_p$ increases strictly with $y$ and, by symmetry, with $x$. This proves that the capacity increases for every state in this family with $0<p<1$, including the separable inputs with $p\leq1/3$. For $p=0$, the capacity is $2\max(x,y)$.

The increase in the even-sector population imbalance outweighs any reduction in the odd-sector splitting. For $p=0.4$ and $\ell=0$, the concurrence vanishes at $R_B\simeq1.00142$. The capacity continues to increase as the horizon limit is approached [Figs.~\ref{fig:mixed}(a) and \ref{fig:mixed}(b)]. At fixed radii, increasing $\ell$ weakens both channels, reducing the enhancement and mitigating entanglement loss. At the other endpoint, where $p=1$, Eq.~(\ref{mixed}) gives $C_1=2$ for all $x,y$. The contrast with Eq.~(\ref{bell}) shows why the initial concurrence alone cannot predict the capacity response.

\begin{figure*}[t]
\centering
\includegraphics[width=0.98\textwidth]{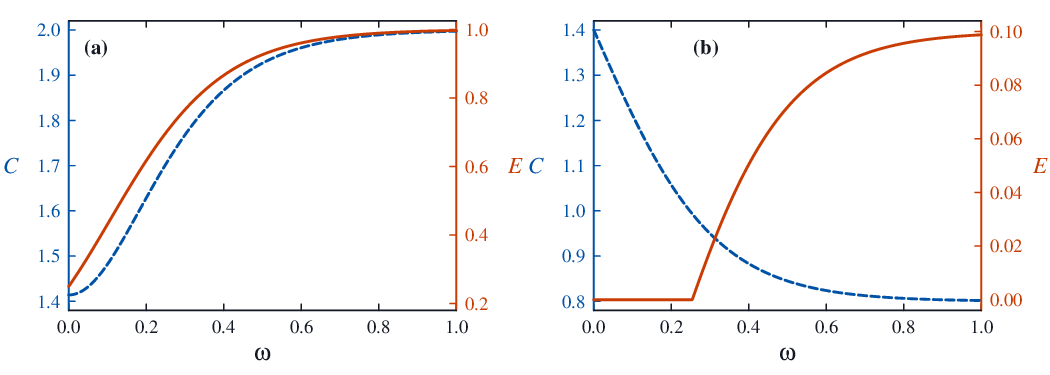}
\caption{\label{fig:freq}Frequency dependence of the capacity and concurrence for (a) $\ket{\Phi^+}$ and (b) $\rho_{0.4}$ at $R_A=R_B=1.05$ and $\ell=0.4$. The dashed blue curve shows the capacity (left axis), and the solid orange curve shows the concurrence (right axis). The two axes have different scales. In panel (b), the concurrence is zero to the precision shown for $\omega\leq0.2543$.}
\end{figure*}

\subsection{Local frequency and Lorentz symmetry breaking}

For equal radii $R_A=R_B=R$, the two mixing probabilities coincide. Setting $x=y=q$ in Eqs.~(\ref{bell}) and (\ref{mixed}) gives
\begin{equation}\label{equal}
 \begin{aligned}
 C_{\Phi}&=2\sqrt{(1-q)^2+q^2},\\
 C_p&=2[p+(1-p)q].
 \end{aligned}
\end{equation}
The second line separates the input capacity $2p$ from the gain $2(1-p)q$. For example, as the frequency decreases toward zero ($q\to1/2$), the capacity of $\rho_{0.4}$ rises from $0.8$ to $1.4$, while the concurrence drops from $0.1$ to zero. For $\ket{\Phi^+}$, the capacity instead falls from $2$ to $\sqrt{2}$ (Tab.~\ref{tab:limits}).

\begin{table}[b]
\caption{\label{tab:limits}Capacity and concurrence at equal radii $R>1$ in the high- and low-frequency limits. Energies are in units of the Ising coupling.}
\centering
\begin{ruledtabular}
\begin{tabular}{lcccc}
&\multicolumn{2}{c}{$\omega\to\infty$}&\multicolumn{2}{c}{$\omega\to0^+$}\\
\cline{2-3}\cline{4-5}
Input & $C$ & $E$ & $C$ & $E$\\
\hline
$\ket{\Phi^+}$ & $2$ & $1$ & $\sqrt{2}$ & $1/4$\\
$\rho_{0.4}$ & $0.8$ & $0.1$ & $1.4$ & $0$\\
$\rho_{0.8}$ & $1.6$ & $0.7$ & $1.8$ & $(16-\sqrt{41})/40$\\
$\ket{\Psi^+}$ & $2$ & $1$ & $2$ & $1/2$\\
\end{tabular}
\end{ruledtabular}
\end{table}

Fig.~\ref{fig:freq} shows the reverse scan, from low to high frequency. In panel (b), the concurrence becomes nonzero above a finite threshold frequency. For $p=0.4$, setting the second argument of the maximum in Eq.~(\ref{mixed}) to zero yields $q_c=(2\sqrt{14}-7)/3$. The corresponding frequency is
\begin{equation}\label{threshold}
 \omega_c=\frac{\ln[(1-q_c)/q_c]}
 {8\pi\sqrt{(1+\ell)(1-1/R)}} .
\end{equation}
At $R=1.05$ and $\ell=0.4$, $\omega_c\simeq0.2543$. Below this threshold, the capacity continues to rise as the frequency decreases, although the state is separable.

The geometric interpretation depends on what is held fixed. At fixed $R_A$ and $R_B$, Eq.~(\ref{mix}) depends on $\omega$ and $\ell$ only through $\omega\sqrt{1+\ell}$. A change in $\ell$ is therefore indistinguishable from a rescaling of the frequency unless the frequency is independently calibrated. At a fixed small proper distance $\zeta$ from the horizon, Eqs.~(\ref{distance}) and (\ref{rindler}) give $\sqrt{F}\simeq\kappa\zeta$ and hence $\tan\alpha\simeq e^{-\pi\Omega\zeta}$. The explicit dependence on $\ell$ then cancels to leading order.

\section{Conclusions}

In this work, we have investigated the effects of Hawking radiation on quantum battery capacity in a Lorentz-violating black hole spacetime. Our results reveal that Hawking radiation can enhance the capacity of a two-qubit Ising battery, with the degree of enhancement depending sensitively on the initial quantum state, the observers' radial positions, and the mode frequency. By contrast, Hawking radiation degrades quantum entanglement and can even destroy it completely for certain mixed initial states. For noisy odd-parity Bell states, the battery capacity increases monotonically with the strength of Hawking mixing. For the even-parity Bell state, the capacity varies nonmonotonically and reaches a minimum when the two local mixing probabilities coincide. We show analytically that the enhancement originates from the redistribution of occupation probabilities, which increases the combined weight of the two largest eigenvalues of the accessible density matrix. Remarkably, the battery capacity can continue to increase even after entanglement vanishes.

The capacity gain is more pronounced at low frequencies. At fixed radii and local frequencies, increasing the Lorentz-violation parameter reduces this gain. The influence of Lorentz symmetry breaking on battery capacity can be understood in terms of an effective rescaling of the mode frequency. These findings establish a direct connection between Hawking-induced spectral redistribution and quantum battery capacity, providing insight into how gravitational effects can modify the energy-storage potential of quantum systems in curved spacetime. Future work could examine whether this enhancement persists for more general battery Hamiltonians and how it affects quantum charging protocols in relativistic settings.

\begin{acknowledgments}
This work was supported by the National Natural Science Foundation of China (Grant No.~12575056), the Natural Science Foundation of the Liaoning Scientific Committee (Grant No.~2026-MS-281), and the Liaoning Revitalization Talents Program (Grant No.~XLYC2503099).
\end{acknowledgments}

\section*{Conflict of interest}
The authors declare no conflicts of interest.

\end{document}